\documentclass[twocolumn]{aastex701}
\usepackage{amsmath}
\usepackage{xcolor}

\newcommand{\mas}{\,mas}

\begin{document}
\shorttitle{A flare beside a black hole, resolved by Gaia}
\shortauthors{Plavin}

\title{Not the Black Hole: Gaia Resolves a Flare\\ in an Active Galaxy into a Likely Supernova beside the Nucleus}

\author{Alexander Plavin}
\altaffiliation{Alexander Plavin is a Jansky Fellow of the National Radio Astronomy Observatory.}
\affiliation{National Radio Astronomy Observatory, P.O. Box O, 1011 Lopezville Road, Socorro, NM 87801, USA}
\email{alexander@plav.in}

\begin{abstract}
Flares at the centres of galaxies show how black holes feed and tear stars apart. But stars also explode there, and images from the ground easily blend such a supernova with the nucleus. Gaia can tell them apart: for ten years this satellite scanned the whole sky again and again, resolving details of about $0.1''$. We demonstrate this with a visible flare of 2019 in the Seyfert galaxy NGC\,2110, which had been attributed to its active nucleus. Gaia's individual observations, now public, show that the light came from a separate source, $0.65''$ or 110\,pc in projection from the black hole. The source outshone the visible nucleus, faded fivefold in 54 days, and was absent both before and after. Its luminosity, its fading and its spectra, also taken by Gaia, show that it was most likely a supernova. To our knowledge, this is the first transient separated from a galaxy's nucleus in Gaia's published pixels. Gaia could have revealed a source ten times fainter, or one several times closer to the nucleus. Its archive holds such observations for galaxies over the whole sky. They can uncover supernovae that hide among the flares ascribed to black holes, and leave a cleaner sample of flares that are truly nuclear.
\end{abstract}

\keywords{Supernovae (1668) --- Active galactic nuclei (16) --- Galaxy nuclei (609) --- Transient sources (1851) --- Time
domain astronomy (2109) --- Astrometry (80) --- Gaia (2360)}

\section{Supernovae among the flares of galactic nuclei}
\begin{figure*}[!t]
\centering
\includegraphics[width=\textwidth]{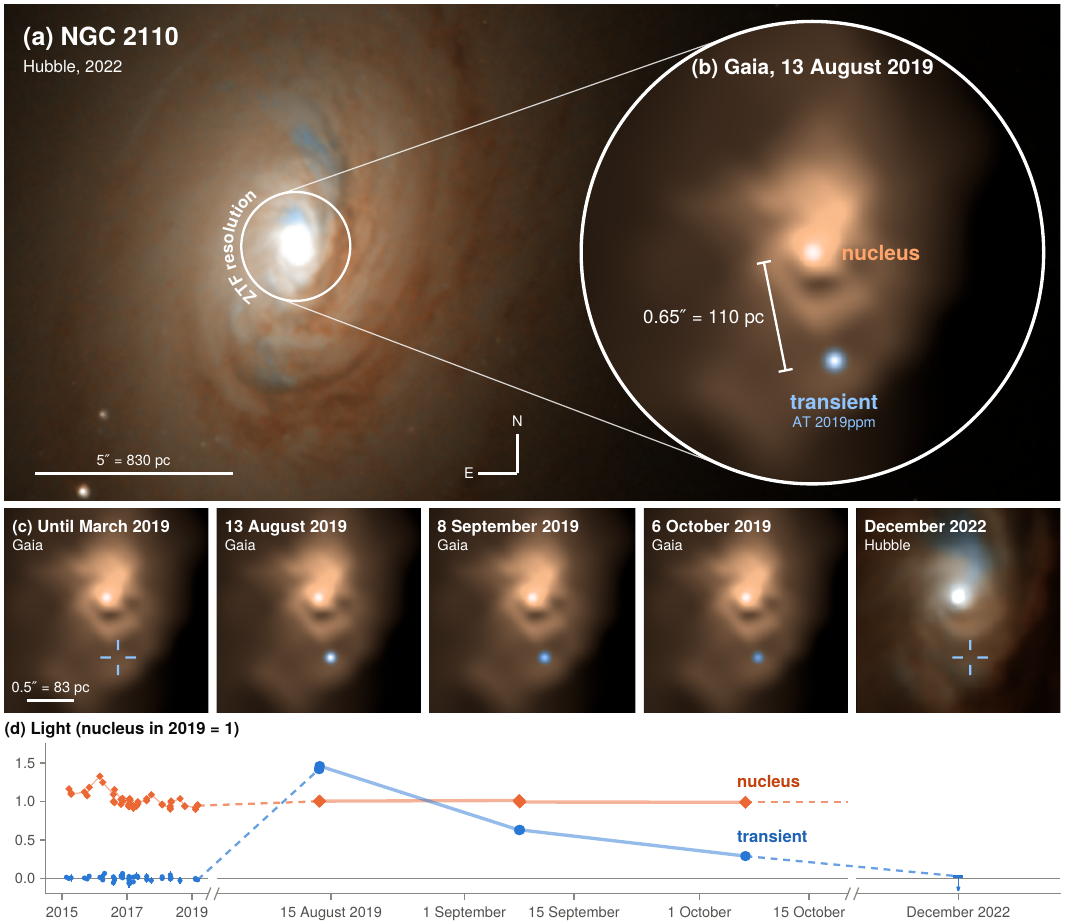}
\caption{\textbf{The flare of 2019 came from a new source beside the nucleus of NGC\,2110.}
\textit{(a)} The galaxy seen by Hubble. Circle: resolution of the ZTF survey in its $g$ images of September 2019, $2.8''$ (median full width at half maximum).
\textit{(b)} The inside of this circle on 13 August 2019, reconstructed from Gaia's data: the galaxy from all passes before the event, with the new source, the transient AT\,2019ppm, added as measured on that day (Figure~\ref{fig:gaia}). Hue shows Gaia's colours, one for the galaxy with its nucleus and one for the transient, with raised color contrast. Point source is drawn $0.06''$ wide.
\textit{(c)} The centre over time. Between Gaia frames only the transient changes (crosses: its position).
\textit{(d)} Light of both in single Gaia passes, with formal $1\sigma$ errors, and Hubble's $3\sigma$ limit. Dashed lines join them across times without data. North is up, east is left.}
\label{fig:hero}
\end{figure*}

When the centre of a galaxy suddenly brightens, its black hole is the natural suspect. Such flares show how black holes
swallow gas and how they tear apart stars that come too close, in tidal disruption events. But stars also explode near the
centres of galaxies, and from the ground the two are easily confused. Supernovae are in fact the rule: the Zwicky Transient
Facility \citep[ZTF;][]{Bellm2019} found 202 transients within $0.5''$ of galaxy centres that could be classified from a
spectrum, and 181 of them were supernovae, only 10 tidal disruptions \citep{Concepcion2026}. An earlier search gave the same picture,
with 95\% supernovae \citep{Dgany2023}. Most galaxies in these samples had no known active nucleus; where the nucleus itself varies, the confusion is harder still to resolve. More than half of
the candidates of \citet{Concepcion2026} never got a spectrum, and by their colours most of these are probably supernovae too.

A precise position can tell the two apart, because the black hole sits at the centre and a supernova need not. From the ground,
small offsets are easily overlooked. AT\,2024tvd was classified as a tidal disruption partly for its seemingly central location, and only a closer look at its position, first by ZTF and then by Hubble, placed it $0.9''$ from the nucleus \citep{Yao2025}. In the ZTF search of \citet{Dgany2023}, the measured offsets did not help to
separate tidal disruptions from supernovae, and the authors looked to data of higher resolution.

Gaia provides them. Surveys from the ground watch the whole sky but blur it, while the Hubble Space Telescope is sharp but
sees only what it is pointed at. Gaia did both at once. From July 2014 to January 2025 it scanned the whole sky, returned to every place
several times a year, and resolved details of about $0.1''$ in visible light \citep{Gaia2016}. No other telescope has combined these. Gaia therefore observed many galaxies during a flare, whether or not anyone knew of it. Its fourth data release \citep[DR4, December
2026;][]{GaiaDR42026} is the first to include the pixels of individual observations, up to January 2020.

Here we show what these pixels can do, with a case that we came upon while studying active nuclei. Among about 13,000 radio-bright ones, selected with very long baseline interferometry (VLBI), it is the only clear-cut case: a second point of light had appeared beside the nucleus (Figure~\ref{fig:hero}).
NGC\,2110 is a Seyfert galaxy about 110 million light-years away\footnote{We adopt 34.3\,Mpc, at which $1''$ is 166\,pc, from a recession velocity of 2335\,km\,s$^{-1}$ \citep{Rosario2010} and a Hubble constant of 68\,km\,s$^{-1}$\,Mpc$^{-1}$. Published values of 30--37\,Mpc give a separation of 95--116\,pc.}, and
its active nucleus is among the brightest of its class in hard X-rays \citep{Marinucci2015}. On 7 September 2019 ZTF reported
a transient there, AT\,2019ppm, and noted the known active nucleus \citep{ZTF2019ppm}. The event was then attributed to that nucleus
\citep{HerviasCaimapo2024}, the natural reading of the data available. Gaia shows that it came from beside the nucleus, most likely from a supernova.

\section{The visible flare did not come from the nucleus}\label{sec:source}

\begin{figure*}[!t]
\centering
\includegraphics[width=\textwidth]{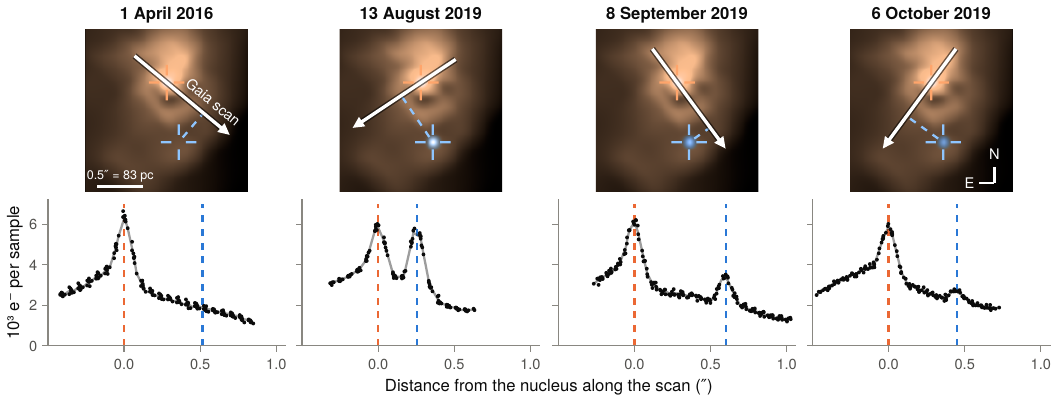}
\caption{\textbf{Gaia's raw data show a second peak in 2019, where one fixed source should appear, and it fades.}
\textit{Top:} the centre as in Figure~\ref{fig:hero}, for illustration only. Crosses: the nucleus (orange) and the transient (blue). White arrow: the line of Gaia's scan, along which the samples below are plotted. Blue dashes run across the scan, where a single pass is blind, from the transient to its place on this line. North is up, east is left.
\textit{Bottom:} the samples of one pass from eight detectors, nothing subtracted, and their mean (grey). Dashed: one fixed position for each source, from peaks fitted to the raw samples of all five passes of 2019. The distance between them changes only with the direction of the scan.}
\label{fig:gaia}
\end{figure*}

The new source is visible in Gaia's raw data, with nothing subtracted (Figure~\ref{fig:gaia}). In April 2016 there is one
peak, the nucleus, on top of the smooth light of the galaxy. On 13 August 2019 there are two of similar height. On 8 September and 6 October the
second peak is there again, fainter each time. All eight detectors that we use agree, and so do Gaia's two telescopes wherever both observed. We call one crossing by one of them a \textit{pass}, and the crossings by both, about two hours apart, a \textit{visit}.

Each profile in Figure~\ref{fig:gaia} is a cut through the sky along the direction in which Gaia scanned. It shows how far apart the two
sources are along this line, but not across it. The peaks are $0.25''$, $0.60''$ and $0.45''$ apart on the three dates because Gaia
crossed the galaxy in three directions, and one fixed point on the sky explains all three. The raw peaks of August and
September alone predict a separation of $447\pm3$ milliarcseconds (mas) for October, and we measure $452\pm4$\mas.

To measure the position, we made an image of the galaxy and its nucleus from the 59 usable passes before the event
(Plavin et al., in preparation) and added a single point for the five passes that followed. All five agree on one
position, $0.650''\pm0.002''$ from the compact radio core that marks the black hole \citep{PetrovKovalev2025}. This is
110\,pc, or about 350 light-years, in projection. The visible optical nucleus itself coincides with the radio core, within only $5\pm4$\mas{} from it. Tests with a nearby star and with artificial points support this precision (Appendix~\ref{app:gaia}).

This source is AT\,2019ppm. The light that ZTF recorded follows Gaia's measurements of the source alone
(Figure~\ref{fig:sn}a), and no flare of the nucleus is needed. On 13 August the source had a magnitude of $G=17.6$ in Gaia's broad
visible band and was 1.4 times as bright as the nucleus. By 6 October it had faded fivefold, to $G=19.3$, while the visible nucleus was on average only 4\% or 12\% brighter than usual, depending on the method (Figure~\ref{fig:hero}d; Appendix~\ref{app:gaia}). ZTF's own images agree, once one looks for an offset: they show the added light lying $\approx 0.5''$ south of the nucleus (Appendix~\ref{app:other}).

Gaia's on-board software had noticed the source as well, in all five passes. Later processing, however, assigned these detections to two objects already in the catalogue, one of them the nucleus. The catalogue therefore lists no new source, but a nucleus that seems to brighten by more than a magnitude on 13 August. Only the pixels show what really happened.

\section{Most likely a supernova}\label{sec:nature}

\begin{figure*}[!t]
\centering
\includegraphics[width=\textwidth]{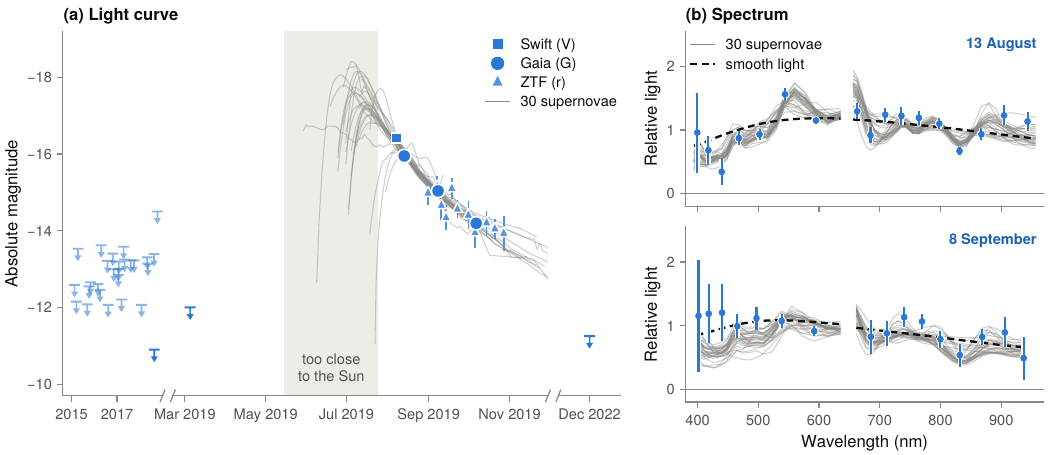}
\caption{\textbf{The source behaves like a supernova.}
\textit{(a)} Its absolute magnitude, corrected for dust in the Milky Way; of ZTF, only the $r$ band. Arrows: $3\sigma$ limits of Gaia and Hubble.
\textit{(b)} Its light in Gaia's spectra, without the galaxy and divided by Gaia's response; the gap parts the blue and the red spectrograph. Points: means of two passes and three samples. Errors: scatter in passes without the source. Smooth light: thermal, of the best temperature on each date.
The supernovae are the same in both panels: 30 of 126 published ones, selected because they can match Gaia's and Swift's brightness and Gaia's spectra together (Appendix~\ref{app:type}). Their dates, dust and brightness were left free; most had to be made fainter, by up to 2.5\,mag, so (a) tests their fading and not their luminosity.}
\label{fig:sn}
\end{figure*}

Its luminosity, its history and its spectrum together make a supernova the most likely origin of the source. It was as luminous as one: on 7 August the Swift satellite measured an absolute
magnitude of $-16.4$ in the $V$ band, corrected for dust in our own Galaxy (\citealt{Schlafly2011}; Appendix~\ref{app:other}). This is ordinary for a
supernova \citep{LiW2011b}, and the unseen peak was at least as bright. Novae are more than a hundred times fainter
\citep{Czekala2013}, and the brightest well-studied stellar mergers and outbursts that massive stars survive also fall short
\citep{Pastorello2019,Pastorello2019b,SmithN2011}.

It also behaved like one: it appeared once, faded within months and did not return (Figure~\ref{fig:sn}a). Gaia saw nothing at its
position in the four years before, and on 5 March 2019 any light there was less than 3\% of that in August. The peak probably went unseen
because the galaxy was too close to the Sun from mid-May to late July. In Hubble images of December 2022, any remaining light is less than about 2\% of that in August 2019
(Appendix~\ref{app:hubble}).

Finally, its spectrum favours a supernova. Gaia's own coarse spectra, the only ones we know of, show broad rises and dips like those that the fast debris of a
supernova imprints on its light (Figure~\ref{fig:sn}b). Published supernovae match these spectra and the fading together, within the noise, while smooth light
fits worse (Appendix~\ref{app:type}). Supernovae of type Ia, the explosions of white dwarfs, match best, and the old stars that dominate at this position
\citep{Diniz2019} do produce them.

The one serious alternative is a tidal disruption, not by the central black hole, which is at least 110\,pc away, but by a second massive one. Such events are
known, though farther from the nucleus \citep{Yao2025,LiWenkai2026}, and one could match the luminosity and the fading. Its hot, smooth light, reddened by dust,
would fit Gaia's spectra worse, but we could not test for the broad lines of real disruptions and do not exclude one. It would be a rare find. Near the centres
of galaxies, supernovae outnumber tidal disruptions 18 to 1 in the classified ZTF sample, and only a few per cent of all disruptions are thought to happen away
from the centre \citep{Desai2026,Rom2026}, though perhaps more in massive galaxies \citep{Guolo2026}. Other explanations are excluded or need very special
circumstances (Appendix~\ref{app:alternatives}).

In the same weeks the Atacama Cosmology Telescope (ACT), which cannot separate the two positions, recorded a millimetre flare of the galaxy
\citep{HerviasCaimapo2024}, about 180 times too bright for an ordinary supernova. Most likely it came from the nucleus, which alone had reached a similar flux, though at a higher frequency, in
2018. The timing is a curious coincidence, but not an extreme one, as this nucleus flares repeatedly. Less probably, a tidal disruption beside the nucleus made both flares (Appendix~\ref{app:mm}). Either way, the
visible light came from beside the nucleus.

\section{Gaia can clean the sample of nuclear flares}\label{sec:reach}

\begin{figure}[!t]
\centering
\includegraphics[width=\columnwidth]{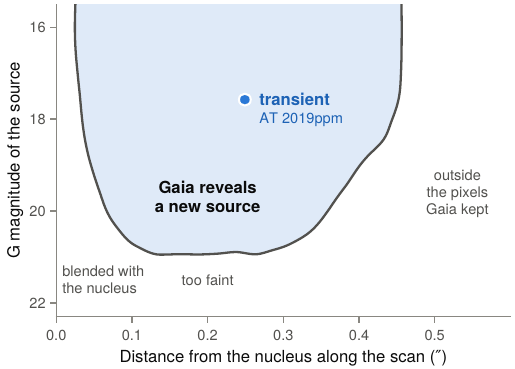}
\caption{\textbf{Gaia can reveal sources much fainter than ours, and much closer to a nucleus.}
Shaded: where artificial sources are found, above 13 times the noise in both telescopes, in at least half of the visits. Their distance is along the scan, the only direction in which a pass resolves them (Figure~\ref{fig:gaia}). To the left they blend with the nucleus; to the right too little of their light falls into the small window of pixels that Gaia kept around the nucleus. Point: the transient AT\,2019ppm on 13 August 2019, $0.25''$ from the nucleus along that scan but $0.65''$ on the sky. The sources were added to real data of 1477 active nuclei; beside NGC\,2110 itself the limit is about 1\,mag brighter.}
\label{fig:reach}
\end{figure}

Resolving a flare from the nucleus is a test that works in both directions. A flare that Gaia resolves did not come from the central black
hole, and is most often a supernova, as expected early in the mission \citep{Blagorodnova2016}. A sufficiently bright flare that Gaia crossed in several directions and still did not resolve
lies within about $0.1''$ of the nucleus, five times closer than the limit of about $0.5''$ within which surveys from the ground commonly call a transient nuclear
\citep[e.g.][]{Concepcion2026}. Some supernovae will remain even there, but far fewer. Such flares would be a cleaner basis for learning how often
black holes disrupt stars and how they feed.

On 13 August, NGC\,2110 was an easy case: in our search of 13,330 active nuclei, it stands far above every other signal. We added artificial sources to real Gaia data of 1477 of them to see how much fainter and closer
a source could be (Figure~\ref{fig:reach}). At $0.1''$ along the scan, a visit by both telescopes has an even chance to reveal a source of $G=20.7$, and at half that distance one of $G\approx19$.
NGC\,2110 itself, in a bright galaxy, is harder than most: in its earlier visits, a source at the same distance along the scan could be found down to $G=20.0$, ten times fainter than ours. The direction of the scan matters too. Ours was $0.65''$ away on the sky, but only $0.25''$ along the scan of that day.
In slightly more than half of the visits our search would miss such a source, mostly because it lies outside the window around the nucleus. Ours did on 8 September and 6 October; we see it then (Figure~\ref{fig:gaia}) only because Gaia gave it a window of its own.

NGC\,2110 is not the only galaxy where Gaia can do this. Its catalogue also holds more than 20 supernovae within $1''$ of a
galaxy's nucleus but apart from it (Appendix~\ref{app:known}). Those had already been classified as supernovae; they show that
Gaia separates such events from nuclei. AT\,2019ppm is different: it was known, but taken for a flare of the
nucleus, and only Gaia's pixels revealed that it was not. Other work has found transients near the centres of galaxies in Gaia's
light curves and catalogue \citep{KostrzewaRutkowska2018,McDermott2026,Fazal2026,Ray2026}. Among nuclei selected by their infrared and radio
flares, small shifts of the combined light placed 20 of 21 flares within 25\mas{} of the centre \citep{Majumdar2026}: truly nuclear flares pass this kind of test. The pixels, already used to image quasars \citep{Mao2026},
make it direct. To our knowledge, ours is the first transient separated from a nucleus in them, and they show it even where the catalogue misses it.

There are limits. Visits are typically two months apart, so a source visible for two months is caught by both telescopes only about half of the time.
Pixels exist only around objects that Gaia noticed, and dust can hide a supernova altogether. The published pixels cover five and a half years, including
the first 22 months of ZTF; the final release, expected not before the end of 2030, will extend them to January 2025 \citep{GaiaDR42026}.

New events will be placed precisely by the Rubin Observatory \citep{Ivezic2019}. Past ones cannot be observed again, but Gaia may already have recorded where their
light came from: the black hole, or a star that exploded beside it.

\begin{acknowledgments}\sloppy%
This work has made use of data from the European Space Agency (ESA) mission Gaia, processed by the Gaia Data Processing and Analysis
Consortium (DPAC). It is based on observations with the Samuel Oschin Telescope at the Palomar Observatory as part of the Zwicky Transient Facility; on
observations made with the NASA/ESA Hubble Space Telescope (programmes 5479, 8610, 15350, 15444); and on public data of the Neil Gehrels Swift Observatory.
This paper makes use of the following ALMA data: ADS/JAO.ALMA\#2012.1.00474.S, ADS/JAO.ALMA\#2015.1.00419.S, ADS/JAO.ALMA\#2016.1.00839.S, ADS/JAO.ALMA\#2018.1.01112.S, ADS/JAO.ALMA\#2019.1.01230.S, ADS/JAO.ALMA\#2021.1.00812.S, ADS/JAO.ALMA\#2024.1.01245.S. ALMA is a partnership of ESO (representing its member states), NSF (USA) and NINS (Japan), together with NRC (Canada), NSTC and ASIAA (Taiwan), and KASI (Republic of Korea), in cooperation with the Republic of Chile. The Joint ALMA Observatory is operated by ESO, AUI/NRAO and NAOJ.
The National Radio Astronomy Observatory and Green Bank Observatory are facilities of the U.S. National Science Foundation operated under cooperative agreement by Associated Universities, Inc.
Claude (Anthropic) was used to assist with the text and figures.
\end{acknowledgments}

\facilities{Gaia, PO:1.2m (ZTF), Swift (UVOT, XRT), ALMA, HST (WFPC2, WFC3, ACS), ACT}
\software{Julia 1.13, GaiaPixels.jl (\url{https://github.com/aplavin/GaiaPixels.jl}), Makie 0.24 \citep{Danisch2021}, GaiaXPy 3.0.0 (ESA/Gaia DPAC)}

\medskip \section*{Data availability} All data are publicly available in archives.

\appendix

\section{Gaia's measurements}\label{app:gaia}
\twocolumngrid

\begin{deluxetable}{lccc}[!t]
\tabletypesize{\footnotesize}
\setlength{\tabcolsep}{3pt}
\tablecaption{The five passes from August 2019 on\label{tab:passes}}
\tablehead{\colhead{Transit} & \colhead{Date (TCB)} & \colhead{$G$} & \colhead{Miss (mas)}}
\startdata
116930883767775869 & 2019-08-13 11:30 & $17.59\pm0.01$ & $+0.1\pm0.6$ \\
116934976065304471 & 2019-08-13 13:16 & $17.56\pm0.01$ & $-0.5\pm0.8$ \\
118342853831696416 & 2019-09-08 00:20 & $18.48\pm0.02$ & $+0.6\pm0.8$ \\
118346946094470119 & 2019-09-08 02:06 & $18.47\pm0.02$ & $-0.8\pm0.8$ \\
119939429437190996 & 2019-10-06 21:17 & $19.32\pm0.04$ & $+2.7\pm1.7$ \\
\enddata
\tablecomments{Transit: DR4 \texttt{transit\_id} of the pass. TCB: barycentric coordinate time, the time scale of Gaia's data. $G$: brightness of the transient source; magnitudes are good to 0.1--0.2\,mag, their changes to the formal errors given. Miss: distance along the scan from the common position; 1\mas{} is to be added to its error in quadrature.}
\end{deluxetable}

\textit{Position.} The transient source was at right ascension $88.0473647^\circ$, declination $-7.4564319^\circ$ (International
Celestial Reference System), 129\mas{} west and 637\mas{} south of the radio core. The formal error is 0.5\mas{} per coordinate,
and we adopt 1\mas{} from two tests: the analysis recovers the catalogue position of a star $8''$ away to 0.4\mas{} in each coordinate, and artificial points to 1--2\mas. The Gaia team advises using the pixels only for qualitative work until its description of the instrument's blur is published with the final release \citep{GaiaDR42026}; these tests show that our own description of the blur is good enough here. For the distance from the radio core we adopt 2\mas, because the published position of the core has itself changed by up to 2.7\mas{} between releases. Simple peaks fitted to the raw samples agree within 2\mas.

\textit{Nucleus.} In our model the nucleus was about 4\% brighter in the five passes than in 2016--2019. Its own samples, compared without a model of the
galaxy to quiet passes along the same lines, give $+12\pm4\%$; quiet visits differ by up to 12\%. The nucleus has varied more in other years, and a flare between the three dates cannot be excluded.

\textit{Catalogue.} The August detections were filed under the nucleus, the later ones under an older entry listed with $G=18.8$ at $0.12''$ from the new source. That entry was not a star there: its earlier windows hold only $32\pm32$ electrons at the position, against 8000 on 13 August.

\textit{Search and sensitivity.} We searched the windows of 13,551 radio-selected active nuclei; both telescopes crossed 13,330 of them within a few hours at least once. After subtracting the constant light of the galaxy and the nucleus, whose brightness was left free, we tried an additional point at every place; it had to appear at the same place in both telescopes. NGC\,2110 is the most prominent case, with a factor of 43 excess over noise on 13 August. The next-strongest signal, at 12 times the noise, lies in line with a bright star $4''$ away, hinting at instrumental effects.

For Figure~\ref{fig:reach} we added points at up to $1''$, in random directions, to the raw samples of 1477 nuclei with $G=16$--21.5 and searched them in the same way. A point counts as found if its position is within $0.1''$ of the true one along the scan.

\section{Other telescopes}\label{app:other}\label{app:hubble}

We compared the Swift image of 7 August 2019 with those of 2008, 2009 and February 2019. The added light
has $V=17.25\pm0.13$, 11 times the scatter between exposures. As a check with another telescope, we fitted 42 ZTF images \citep{Masci2019} jointly, with the position left free. This puts the
added light $0.53\pm0.14''$ south and $0.03\pm0.10''$ east of the nucleus, in agreement with Gaia's position and not with the nucleus.

Hubble's $3\sigma$ limits at the position correspond to absolute magnitudes of $-10.9$ in August 2018 (filter F645N) and
$-11.3$ in December 2022 (F814W), taking the flux as equal in all filters.

\section{Gaia's spectra}\label{app:type}

Two passes on each of 13 August and 8 September give four spectra. From each we subtract the galaxy as recorded in earlier
passes of similar scan direction, with a free level. The source is then detected at $13\sigma$ on 13 August and $4.5\sigma$ on
8 September. We compared the spectra and the fading with published supernovae of all common types \citep{Guillochon2017,Vincenzi2019}, leaving age, brightness and dust free. The 30 shown in Figure~\ref{fig:sn} match acceptably: more than 5\% of their simulated copies fit as badly.
A type Ia supernova fits best, and within the noise. The best core-collapse supernova is worse by $\Delta\chi^2=23$, smooth thermal light by 43, a tidal disruption, also with dust left free, by 56, and the smooth spectrum of a jet by 75. The tidal disruption was modelled as hot thermal light, without the broad lines of real ones.

\section{The millimetre flare}\label{app:mm}

\begin{figure}[!t]
\centering
\includegraphics[width=\columnwidth]{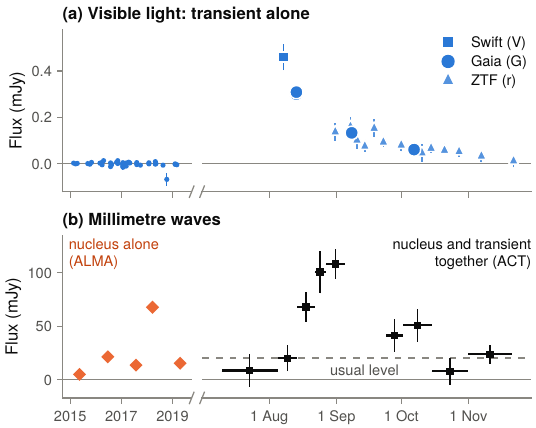}
\caption{\textbf{The millimetre flare rose while the visible light faded.}
\textit{(a)} The transient alone; small points at left are from Gaia.
\textit{(b)} Left: the nucleus alone, with ALMA at 229--257\,GHz; it had flared in March 2018. Right: total flux of the galaxy at 98\,GHz from ACT \citep[][]{HerviasCaimapo2024}, averaged over the horizontal bars. Errors are $1\sigma$.}
\label{fig:mm}
\end{figure}

ACT saw the total flux of the galaxy rise from mid-August 2019, while the visible light was fading (Figure~\ref{fig:mm}). In the month before ZTF's report the mean excess was $44\pm9$\,mJy at 98\,GHz \citep{HerviasCaimapo2024}. This is about 180 times the highest luminosity measured near this frequency for the well-studied supernova SN\,2011dh \citep{Horesh2013}; only rare explosions reach it \citep[e.g.][]{Kulkarni1998,Ho2019}.

The nucleus alone can flare this strongly. The Atacama Large Millimeter/submillimeter Array (ALMA) separates the two positions, and on 22 March 2018 it recorded 68\,mJy at 229\,GHz. A fit with sources at both positions gives all of this to the nucleus
and only 0.1\,mJy to the position of the transient. The beam of $0.61''\times0.49''$ does not cause the high value, because observations of 2017 and 2019 blurred to this beam give only 16\,mJy. The steady visible nucleus is no contradiction: dust hides the surroundings of this black hole in visible light
\citep{Moran2007} but lets millimetre waves through. Swift saw no rise in X-rays on 7 August and 8 September.

The timing is a curious coincidence, but not an extreme one: this nucleus flares repeatedly, for weeks to months. We found no ALMA observation from August to December 2019, so the flare itself was never resolved. A tidal disruption beside the nucleus could in principle have made both flares \citep{Sfaradi2025}, but its millimetre light would then have faded about 600-fold or more in two years: ALMA found no source at the position on 19 August 2021, with a $3\sigma$ limit of 74\,$\mu$Jy at 97\,GHz. This is possible: the radio light of the offset disruption AT\,2024tvd also faded very steeply.

\section{Other explanations}\label{app:alternatives}

\textit{Foreground.} Gaia announced 10\,765 transients of all kinds up to the end of 2019 \citep{Hodgkin2021}. If they were
spread evenly over the sky, the chance that even one fell by accident within $0.65''$ of any of the 13,000 nuclei would be about 1 in
3000.

\textit{Jet.} The source lies at the edge of the galaxy's radio jet \citep{Ulvestad1983}. But that would be a very extreme case: the well-known flaring knot HST-1 in the jet of the galaxy M87 faded only 2.4-fold in the year after its peak \citep{Madrid2009}, against fivefold in 54 days here. Gaia also strongly disfavours a smooth spectrum of the transient.

\textit{Reflection.} A cloud small enough to fade this fast, 110\,pc or more from the nucleus, would need an outburst of at least $9\times10^{48}$\,erg\,s$^{-1}$, far above the Eddington luminosity of this black hole, $3\times10^{46}$\,erg\,s$^{-1}$ \citep[for the mass of][]{Moran2007}.

\section{Already known supernovae beside nuclei in Gaia}\label{app:known}

To test on known cases whether Gaia separates supernovae from nuclei, we looked in its catalogue for classified supernovae
found in the inner parts of galaxies in 2014--2020. In 23 cases a source $0.33''$--$0.95''$ from the nucleus
either existed only at the time of the supernova or was then significantly brighter than in every other pass, with matching
position and brightness. This is a lower limit, as we kept only secure matches. Unlike AT\,2019ppm, none of these needed Gaia to be recognised as a supernova.

\bibliographystyle{aasjournalv7} \bibliography{refs}

\end{document}